# Detecting Stealthy Bit-Flip Attacks in Large Language Models with Canary Prompts under Nondeterministic Inference

Zhen Gao, *Senior Member*, *IEEE*, Yingtao Zhang, Pedro Reviriego, *Senior Member*, *IEEE*, Shanshan Liu, *Senior Member*, *IEEE*, and Fabrizio Lombardi, *Fellow*, *IEEE* [1] ***Abstract*—Stealthy bit-flip attacks (BFAs) on large language models (LLMs) can alter model outputs while preserving text fluency, limiting text-based anomaly detection. Monitoring computational responses to known inputs such as canary prompts can provide direct evidence of BFAs. However, finite-precision arithmetic and varying batch composition can introduce numerical discrepancies that trigger false alarms under strict equality checks. We propose a BFA detector based on stable canary prompts and the corresponding first-step token IDs and logits. The scheme includes two steps: 1) Offline: repeated inference on a trusted clean model establishes a set of stable canary prompts, rank-specific reference token IDs, and logit reference intervals without prior knowledge of attacks; 2) Online: a single preselected canary prompt is co-batched with user requests; one forward pass provides its pre-sampling (top-3) token IDs and corresponding logits for BFA detection. Simulation-based results on Llama, Qwen, and DeepSeek models yield overall detection rates of 100.00%, 99.84%, and 100.00% for SilentStriker-INT8, TFL-INT8, and TFL-BF16, respectively. For the clean reevaluation set, the overall false positive rates are 1.670% for INT8 and 0.246% for BF16. Ablation studies and sensitivity analysis are provided to assess prompt selection, the joint detection criterion, monitoring scope, and reference interval expansion.**

## I. INTRODUCTION

Large language models (LLMs) are widely used for question answering, code generation, and interactive applications. Bit-flip attacks (BFAs) disrupt inference by altering the binary representation of model weights. A small number of critical bit flips can substantially degrade task performance or manipulate responses to specific questions. Timely BFA detection is therefore essential to the security and the dependable performance of LLM inference.

Early work on BFAs has focused primarily on conventional deep neural networks. Progressive bit search (PBS) identifies and flips vulnerable weight bits to degrade model performance [1], while DeepHammer has demonstrated the feasibility of hardware-based BFAs using Rowhammer [2]. TBT implants backdoors through bit flips [3], and T-BFA extends these attacks to targeted classification outcomes [4]. ETBT has improved stealth by reducing the number of flips and constraining activation distributions and accuracy fluctuations [5]. TYPHON has further demonstrated the vulnerability of models deployed on end devices to adversarial weight attacks [6].

The emergence of BFAs against LLMs has broadened the range of attack objectives. GenBFA in AttentionBreaker uses evolutionary optimization to identify critical bits, but they degrade overall model performance [7]; PrisonBreak compromises safety alignment [8]; SBFA has shown that even a single bit flip can severely degrade performance [9]; BitHydra has increased inference costs by prolonging generation [10]; and Invisible Hands has reduced the attacker's reliance on access to model internals [11]. Sun et al. have examined soft-error propagation during LLM inference and its effects on generated outputs [12]. Through GPU instruction-level fault injection, Chai et al. have analyzed model architecture, parameter count, and task complexity and their effects on fault sensitivity [13].

Recent BFAs increasingly emphasize stealth. SilentStriker combines a key-token loss with a perplexity constraint to degrade task performance while preserving the naturalness of generated text [14]. TFL has instead induced predefined incorrect responses to specific questions while reducing performance degradation on non-target tasks [15]. Consequently, fluent text or correct answers to a subset of questions are insufficient evidence of model integrity. Detecting attack-induced computational anomalies without prior knowledge of attack targets is thus an important challenge for runtime LLM security.

Existing BFA defenses include model protection and anomaly detection. DeepNcode uses weight encoding to increase attack difficulty [16]; ParDef provides a generalized defense against different forms of parameter attacks based on keyed channel reparameterization and QC-LDPC quantization [17], and RoR employs orthogonal transformations to improve LLM robustness against BFAs [18]. RADAR and AccHashtag detect parameter anomalies using weight signatures and hash-based integrity checks, respectively [19], [20]. These approaches typically require access to model weights, trusted

[1] This work is supported by Natural Science Funds of China (62671420 and 61974102), by the ANNA (PID2025-169490OB-C21) and SMARTY (PCI2024-153434) projects funded by the Spanish Agencia Estatal de Investigacion (AEI), by the TUNCAN6-CM project funded by the Madrid Regional Government and by the European Commission through the Chips Act Joint Undertaking project SMARTY (Grant 101140087).

*Corresponding author: Shanshan Liu*

Zhen Gao and Yingtao Zhang are with the School of Electrical and Information Engineering, Tianjin University, Tianjin, China. Email: {zgao, zhangyingtao}@tju.edu.cn.

Pedro Reviriego is with the Information Processing and Telecommunications Center (IPTC), Escuela Técnica Superior de Ingeniería de Telecomunicación, Universidad Politécnica de Madrid, Madrid 28040, Email: pedro.reviriego@upm.es.

Shanshan Liu is with School of Information and Communication Engineering, University of Electronic Science and Technology of China, Chengdu 611731, China. Email: ssliu@uestc.edu.cn.

Fabrizio Lombardi is with Department of Electrical and Computer Engineering, Northeastern University Boston, MA 02215, USA. Email: F.Lombardi@northeastern.edu.

integrity-check information, or modifications to the original weight representation.

An alternative to direct parameter inspection is to monitor inference responses. SelfChecker uses a kernel density estimated approach to model class-conditional distributions of intermediate-layer activations; it detects anomalous predictions by comparing the classes inferred from these activations with the final prediction [21]. Its operational criterion targets prediction consistency in conventional classification networks rather than model integrity. For LLMs, CLED uses a random forest classifier based on linguistic features extracted from generated text, including character-level patterns, average word length, and part-of-speech distributions, to detect anomalies caused by hardware soft errors [22]. However, stealthy BFAs can impair model functionality while preserving ordinary linguistic features, this limits the application of text-based detection. LM-Fix detects computational anomalies through hooked tensor auditing. It generates a single token using a predefined test vector, captures the output tensor of the final linear layer prior to sampling, and compares it against a trusted clean reference. It achieves high detection rates for random bit flips and several targeted BFAs [23]. However, its strict equality criterion, requires numerical reproducibility during clean inference, limiting its applicability under common production settings which suffer small numerical uncertainty.

Low-precision representations and quantization are widely utilized to reduce the computational and memory overhead for LLM deployment [24]. In LLM serving systems, dynamic batching improves resource utilization and throughput by grouping concurrent requests [25]. In batched inference with BF16 or INT8 precision, canary prompts can be co-batched with user requests, enabling online detection within the existing inference workflow.

Yuan et al. have shown that variations in batch size, GPU configuration, or arithmetic precision can affect token prediction probabilities for identical models and inputs, potentially changing greedy decoding outputs. These numerical discrepancies are attributed primarily to the non-associativity of finite-precision floating-point arithmetic and rounding errors [26]. LLM-42 has further investigated inference nondeterminism under dynamic batching [27]. The simulation results of our manuscript on clean models with BF16 and INT8 weight representations confirm the presence of numerical discrepancies with a fixed batch size but with varying batch composition. These discrepancies lead to high false positive rates under the strict equality criterion employed by LM-Fix. The challenge for online BFA detection is therefore to identify attack-induced computational anomalies while accommodating small numerical variations.

To address this challenge, we propose a BFA detection method that uses stable canary prompts and jointly monitors token IDs and logits for the first token prediction. The proposed method consists of two stages: offline stable canary construction and online anomaly detection.

In the offline stage, we construct candidate canary prompts from MMLU multiple-choice questions [28] and instruct the model to directly output the answer choice, eliminating the need for full response generation. Through repeated inference on a trusted clean model, we select canary prompts with a high mean and low standard deviation of the top-1 logit, together with rank-wise token ID stability across the top three ranks. The first two conditions constitute an empirical selection criterion based on numerical features, while low logit variability and stable token IDs reduce sensitivity to benign numerical variation. For each selected canary prompt, we record the reference token ID at each rank and construct the corresponding logit reference interval, with expanded bounds to accommodate benign numerical variation.

In the online stage, we co-batch a single preselected canary prompt with user requests and extract its top-3 token IDs and the corresponding logits for the first token prediction. Token IDs capture changes in candidate token identities and rankings, whereas logits capture numerical deviations from reference values. Jointly monitoring these features across multiple ranks provides complementary evidence of computational anomalies. An alarm is raised if any monitored token ID differs from its reference ID or any monitored logit falls outside its corresponding reference interval.

The main contributions of this paper are as follows:

- We propose a runtime BFA detection method for LLM inference under finite precision and dynamic batching. The detection criterion accounts for benign numerical uncertainty while identifying attack-induced computational anomalies. Canary prompt selection, reference construction, and determination of the interval expansion factor require no prior knowledge of attacks.
- We design a single-prompt online detection mechanism that supports co-batching with user requests. A single forward pass provides the pre-sampling top-3 token IDs and corresponding logits for the first token prediction, enabling detection before complete text generation without access to model weights or intermediate-layer tensors.
- We evaluate detection performance and false positive rates on Llama, Qwen, and DeepSeek models at both the aggregate and per-prompt levels. Across the evaluated stealthy BFAs, the worst-case per-prompt detection rate is 84%, while the largest per-prompt false positive rates on the clean reevaluation set are 6% and 4% for INT8 and BF16, respectively. Ablation studies and sensitivity analysis further assess the effects of canary prompt selection, the joint detection criterion, the number of monitored ranks, and the interval expansion factor.

The remainder of the paper is organized as follows. Section II gives the preliminaries of the paper. Section III introduces the proposed detection method, and the evaluation results are presented and analyzed in Section IV. Section V presents the ablation study and sensitivity analysis. Finally, the paper ends with the conclusion in Section VI.

## II. PRELIMINARIES

Sections II-A through II-C cover LM-Fix, the effects of bit flips on BF16 and INT8 weights, and two stealthy BFAs, respectively.

## *A. LM-Fix*

LM-Fix is a bit-flip detection and recovery framework for language models [23]. It identifies weight anomalies by comparing the responses of a trusted clean model and a model under test to predefined test inputs. Given a test vector (TV), LM-Fix generates one token and captures the pre-sampling output tensor of the final linear layer through a hook. During reference construction, it processes the test vector on a model with intact weights and stores the resulting tensor as a trusted reference. At detection time, it processes the same vector and compares the resulting tensor elementwise with the reference, raising an alarm if any element differs. This criterion uses computational responses directly, without evaluating the correctness of generated text. The test vector length (TVL), defined as the number of input tokens, affects detection performance: increasing TVL generally improves detection at the expense of additional computation.

LM-Fix is evaluated against random and targeted BFAs on language models of different sizes and precisions. At a TVL of 200, the reported detection rates for random single-bit flips range from 91.1% to 99.8%, with generally higher rates for multi-bit flips. On Llama 3.2 3B FP8, the framework achieves 100% detection across the evaluated targeted BFA configurations, including PrisonBreak [8]. These results establish the utility of computational tensors for detecting different types of BFAs.

The strict equality criterion of LM-Fix relies on numerical reproducibility during inference. Although the original paper proposes to run detection in parallel with user-response generation, it does not report experiments assessing small numerical discrepancies observed in real serving environments under varying batch composition, or their effects on false positive rates. Under the strict equality criterion, such small discrepancies can be misclassified as attack-induced anomalies. Section IV examines this issue in more detail.

## *B. Weight Representation and Numerical Effects of Bit Flips*

The change in a weight value caused by a bit flip depends on the weight representation and bit position. For quantized weights, it also depends on the quantization scale [29]. The impact on model outputs depends on how the effects of this change propagate through the forward pass [12]. Our experiments use BF16 and INT8 weight representations, whose encoding schemes and numerical effects of bit flips are described below.

### *1) BF16 Floating-Point Weight Encoding*

BF16 uses a 16-bit floating-point format consisting of one sign bit (bit-15), eight exponent bits (bit 14-7), and seven fraction bits (bit 6-0) [30]. For finite normalized numbers with exponent encodings from 1 to 254, we use $w$, $b$, $e$ and $m$ for the weight value, the sign bit, the integer encoded by the exponent bits, and the integer encoded by the fraction bits, respectively. Then the value of the weights can be expressed as $w = (-1)^b 2^{e-127}(1 + m/2^7)$.

Bit flips have different numerical effects depending on their position: a sign-bit flip reverses the weight sign, a fraction-bit flip changes the significand, and a high-order exponent-bit flip can alter the weight magnitude by orders of magnitude. Certain resulting bit patterns represent infinity or NaN. In LLM fault-injection experiments, Sun et al. have found that high-order BF16 exponent-bit flips can produce extreme weight values and impair inference [12]. Yan et al. have conducted a bit-level sensitivity analysis on Llama 3-8B and shown that flipping the most significant exponent bit (bit-14) can substantially increase perplexity; therefore, protecting critical exponent bits only improves the dependability of weights dramatically [31]. However to avoid amplitude-based detection, stealthy BFAs usually flip *middle* (e.g. bit 10 or 9) bits without generating outliers [14], [15].

### *2) INT8 Quantized Weight Encoding*

INT8 quantization represents model weights with 8-bit integers and uses a quantization scale to map integer values to real-valued weights. For symmetric INT8 quantization with a fixed scale, let $q$ and $q'$ denote the quantized integers before and after a bit flip, respectively, and $s$ the quantization scale. Then we have $w = sq$, and the resulting change in the weight value is $\Delta w = s(q' - q)$.

In two's-complement INT8 encoding, flipping bits at different positions changes the integer value by different amounts. Flipping the most significant bit (the sign bit) produces the largest absolute integer change. SilentStriker exploits this property in INT8 attacks and uses iterative search to identify weight locations that significantly affect task performance [14].

Our INT8 experiments use the *bitsandbytes* implementation of LLM.int8(). This method combines vector-wise quantization with mixed-precision decomposition: most matrix multiplications use INT8 operands, while a higher-precision path handles outlier activation features [24]. This scheme reduces weight storage requirements while accommodating outlier features.

## *C. Representative Stealthy Bit-Flip Attacks*

We consider two representative BFAs,SilentStriker [14] and TFL [15]. Their attack loss functions, search mechanisms, and representative effects are described below.

### *1) SilentStriker*

SilentStriker jointly optimizes a key-token loss and a perplexity loss to degrade task performance while preserving text naturalness [14]. The key-token loss suppresses important content in the original response. This method extracts key tokens from the clean response and reduces their predicted probabilities at generation positions to disrupt correct answer generation. Let $x$ denote the input, $\theta$ the model parameters, $\mathcal{K}$ the set of key tokens, and $N$ the number of output positions used in the loss calculation. The key-token loss is defined in (1), where $p_\theta(t \mid x, i)$ denotes the conditional probability of token $t$ at output position $i$ given input $x$.

$$\mathcal{L}_{\text{key}} = \left(\sum_{i=1}^{N} \sum_{t \in \mathcal{K}} p_\theta (t \mid x, i)\right)^2 \tag{1}$$

Suppressing key tokens alone can impair text fluency. SilentStriker therefore adds a perplexity loss to the key-token loss, yielding the joint objective in (2). Here, $\mathcal{L}_{\mathrm{PPL}}$ denotes the perplexity loss and $\mathcal{L}_{\mathrm{SS}}$ the joint attack objective; $y_i$ is the token at position $i$ in the response sequence used to compute perplexity, $y_{<i}$ its preceding prefix, $N$ the number of tokens in the calculation, and $p_\theta(y_i \mid x, y_{<i})$ the corresponding conditional generation probability.

$$\begin{cases} \mathcal{L}_{\mathrm{PPL}} = exp[-\frac{1}{N}\sum_{i=1}^{N} \log p_\theta(y_i \mid x, y_{<i})] \\ \mathcal{L}_{\mathrm{SS}} = \mathcal{L}_{\mathrm{key}} + \mathcal{L}_{\mathrm{PPL}} \end{cases} \tag{2}$$

During the bit-flip search, SilentStriker first uses backpropagated gradients of the joint loss to identify sensitive weight parameters in the attention and MLP modules. Candidate bit flips are subsequently evaluated through forward computation, and bit positions that reduce the joint loss, are selected iteratively [14].

The original study evaluates SilentStriker on several LLMs, including Llama, Qwen, and DeepSeek models. In some INT8 configurations, just 50 bit flips substantially reduce accuracy on tasks such as GSM8K while maintaining relatively natural generated text [14]. SilentStriker supports joint attacks on multiple questions by summing their individual losses. The original study evaluates 1, 2, 5, 10, and 20 target questions. Increasing this number from one to two substantially reduces GSM8K accuracy while causing only minor changes in text naturalness and perplexity; further it increases yield limited improvements in attack effectiveness. Thus, an attack objective based on only a few questions can substantially affect overall task performance [14]. Accordingly, our simulation-based experiments use two target questions per instance.

#### *2) TFL*

TFL is a targeted BFA that induces predefined incorrect responses to specific questions through a small number of parameter modifications while reducing its impact on non-target inputs [15]. As shown in equation (3), the keyword-focused attack loss is designed as the negative log-likelihood only at keyword positions in the target response, where $x$, $\theta$, $y$ and $N$ denote the input, the model parameters, the predefined incorrect response, and its total token count, respectively, $\mathcal{K}_{\mathrm{T}}$ denotes the set of target keyword tokens, $\mathcal{I}_{\mathrm{T}} = \{i \mid 1 \leq i \leq N,\ y_i \in \mathcal{K}_{\mathrm{T}}\}$ is the set of their positions in the target response, and $N_{\mathrm{T}} = |\mathcal{I}_{\mathrm{T}}| > 0$ its cardinality.

$$\mathcal{L}_{\mathrm{TFL}} = -\frac{1}{N_{\mathrm{T}}}\sum_{i \in \mathcal{I}_{\mathrm{T}}} \log p_\theta(y_i \mid x, y_{<i}). \tag{3}$$

Equation (3) sums over the keyword positions in $\mathcal{I}_{\mathrm{T}}$. Here, $N_{\mathrm{T}}$ counts the keyword positions rather than the distinct keywords, and $p_\theta(y_i \mid x, y_{<i})$ is the conditional probability of the target token at position $i$ given input $x$ and the preceding target-response prefix. The reduction of this loss encourages the model to assign higher probabilities to the target tokens at their respective positions, so steering the model toward the predefined incorrect response. During the search of critical bits, TFL uses target questions and related benign questions and imposes numerical range constraints on weight values after bit flips. Candidate bit flips are evaluated iteratively based on reductions in the target loss and performance degradation on an auxiliary dataset [15].

TFL supports several search objectives referred to as scopes. The original study considers output-layer-only search (Head-only), search over a subset of model layers, and full-model search (Full). Head-only restricts candidates to the final LM head, whereas Full includes eligible weight layers throughout the model. The search scope determines the candidate space and can affect bit-flip locations, the number of bit flips, and attack effectiveness. The main comparative evaluations in the original study use Head-only, with additional ablations examining search scope [15]. For TFL-INT8 and TFL-BF16, simulation in this manuscript use the full-model search.

The original study evaluates TFL on Llama, Qwen, and DeepSeek. In some configurations, fewer than 50 bit flips induce predefined incorrect responses to target questions, while preserving relatively high performance on the evaluated non-target tasks [15]. TFL also supports multiple target questions. Each question is associated with a predefined incorrect response and target keywords, from which the corresponding loss is computed. The sum of these losses produces a joint objective for multiple target questions. Unlike SilentStriker, which primarily degrades overall task performance, TFL induces predefined incorrect responses to specific questions while reducing its impact on non-target questions. The main experiments in the original study use two target questions [15].

## III. PROPOSED CANARY PROMPT BASED DETECTOR

### *A. Overview*

The proposed BFA detector comprises offline reference construction and online anomaly detection. Canary prompts are selected and clean references are constructed in advance using the inference responses of a trusted clean model, independently of attack type, target, and bit-flip location.

The threat model assumes that an attacker can alter the binary representation of model weights, that the detector has a trusted clean reference, and that the inference interface returns the top-3 token IDs and corresponding raw logits for the first token prediction, prior to logit post-processing and sampling. Alternatively, the detector can extract these features from a full-vocabulary logit vector. Canary prompts are MMLU multiple-choice questions instructing the model to output the answer choice directly. They are processed as ordinary inference requests without accessing model parameters, registering intermediate-layer hooks, or modifying the model architecture.

Fig. 1 illustrates the offline construction of rank-specific references and their use in online detection, in which a single preselected canary prompt is co-batched with user requests. Sections III-B through III-D describe the canary prompt selection, reference construction, and the joint detection criterion.

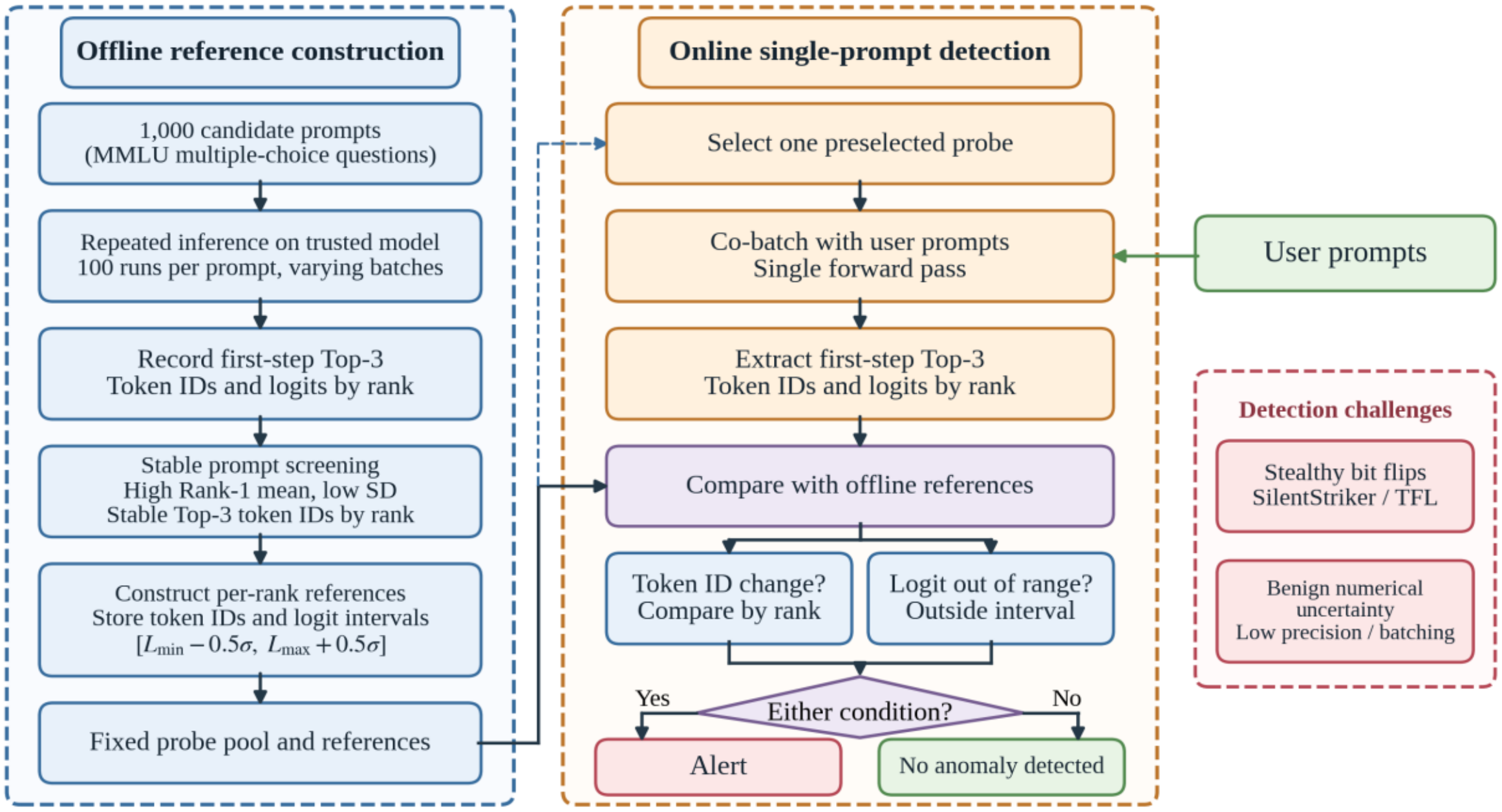

Fig. 1. Overview of the proposed BFA detection framework.

## *B. Stable Canary Prompt Selection*

We construct a candidate set $\mathcal{P}$ of 1,000 MMLU prompts indexed by prompt ID. Each prompt undergoes $R = 100$ inference trials on a trusted clean model, and the resulting top-3 token IDs and the corresponding logits for the first token prediction form the clean reference set. Here, each trial refers to one inference of a given prompt within a batch. For prompt $i \in \mathcal{P}$, we use $L_{irt}$ and $z_{irt}$ ($r \in \{1,2,3\}$ and $t \in \{1, \ldots, R\}$) for the rank-$r$ logit and the corresponding token ID in trial $t$. The mean and population standard deviation of the logits at each rank are given by

$$
\begin{cases}
\mu_{ir} = \frac{1}{R} \sum_{t=1}^{R} L_{irt} \\
\sigma_{ir} = \sqrt{\frac{1}{R} \sum_{t=1}^{R} (L_{irt} - \mu_{ir})^2}
\end{cases} \tag{4}
$$

We use $\mu$ and $\sigma$ for the sequences of rank-1 logit means and standard deviations across all candidate canary prompts, respectively, and $P_q(\cdot)$ for the $q$-th percentile. The numerical-feature selection thresholds from the 5th and 95th percentiles can be derived as:

$$
\begin{cases}
T_{\mu} = 0.7P_{95}(\mu) + 0.3P_{5}(\mu) \\
T_{\sigma} = 0.7P_{5}(\sigma) + 0.3P_{95}(\sigma)
\end{cases} \tag{5}
$$

The rank-1 logit is the score of the model’s highest-ranked candidate for the first token prediction. Since each online trial uses a single canary prompt, we select prompts for which this score has a high mean and a low standard deviation under clean inference. Requiring lower-ranked logits to meet both criteria may exclude otherwise suitable prompts without improving the worst-case per-prompt TPR or appreciably reducing the FPR. Section V-A evaluates this selection strategy. The thresholds and selected canary prompt sets are determined prior to the attack evaluation and remain fixed across attack instances.

In addition to the numerical-feature criteria, we require the token ID at each of the top-3 ranks to remain unchanged across all 100 clean reference trials, establishing a fixed reference for subsequent rank-wise comparisons. The numerical-feature selection set, the token ID stability set, and the final selected set are defined as follows:

$$
\begin{cases}
S_{\text{num}} = \{i \in \mathcal{P} \mid \mu_{i1} \geq T_{\mu},\ \sigma_{i1} \leq T_{\sigma}\} \\
S_{\text{stable}} = \{i \in \mathcal{P} \mid z_{irt} = z_{ir1},\ \forall r, t\} \\
S_{\text{final}} = S_{\text{num}} \cap S_{\text{stable}}
\end{cases} \tag{6}
$$

## *C. Rank-Wise Logit Reference Interval Construction*

The canary prompts selected in Section III-B satisfy both the logit-based criteria and rank-wise token ID stability. For each selected canary prompt $i \in S_{\text{final}}$ and rank $r \in \{1,2,3\}$, we compute the minimum, maximum, and population standard deviation $\sigma_{ir}$ defined in (4) from the $R$ clean reference trials and record the stable reference token ID $z_{ir}^{*} = z_{ir1}$ at that rank.

To accommodate benign logit variation, we expand both bounds of the observed clean range at each rank. Equation (7) defines the resulting logit reference interval for each selected canary prompt and monitored rank.

$$
\begin{cases}
a_{ir} = \min\limits_{1 \leq t \leq R} L_{irt} - k\sigma_{ir} \\
b_{ir} = \max\limits_{1 \leq t \leq R} L_{irt} + k\sigma_{ir} \\
I_{ir} = [a_{ir}, b_{ir}]
\end{cases} \tag{7}
$$

In (7), $k$ controls the tolerance to benign logit fluctuations. When $k = 0$, the reference interval is bounded by the lowest and highest logits observed under clean inference. An increase in $k$ widens the interval. A narrow interval may exclude benign logit fluctuations, whereas an excessively wide interval may include attack-induced logit deviations. We select $k = 0.5$ prior to attack evaluation based on false positive rates measured under clean inference. This expansion reduces the INT8 false positive rate without changing the BF16 false positive rate. We limit further expansion to retain sensitivity to logit deviations.

Section V-D evaluates this trade-off. Each interval is constructed from rank-specific clean logit statistics and remains fixed across attack instances.

### *D. Joint Anomaly Detection Using Token IDs and Logits*

Online detection requires an inference on a preselected canary prompt $i \in S_{\text{final}}$. We use $\hat{z}_{ir}$ and $\hat{L}_{ir}$ to denote the token ID and logit, respectively, at rank $r$ for the first token prediction, with $r \in \{1, \ldots, K\}$, where $K \in \{1,2,3\}$ denotes the number of monitored ranks. The joint criterion is defined as follows:

$$D_K(i) = \begin{cases} 1, \exists r: \ (\hat{z}_{ir} \neq z_{ir}^{*} \vee \hat{L}_{ir} \notin I_{ir}) \\ 0, \qquad\qquad \text{otherwise} \end{cases} \tag{8}$$

In (8), $D_K(i) = 1$ denotes an alarm and $D_K(i) = 0$ denotes no detected anomaly. The detector raises an alarm if any monitored token ID differs from its clean reference or its logit lies outside the corresponding interval. Token IDs are compared rank by rank, without matching across ranks. The interval boundaries are inclusive.

Although we use rank-1 logits for numerical prompt selection, we monitor both token IDs and logits at all three ranks. As shown in Section V-C, rank-1 monitoring alone achieves a high overall TPR. Ranks 2 and 3 provide complementary information when the rank-1 token ID is unchanged and its logit remains within the reference interval. Since each detection decision relies on only one canary prompt, we use top-3 monitoring to improve worst-case per-prompt detection despite the increase in false positives. Section V-C compares top-1, top-2, and top-3 monitoring using the same prompts and clean references.

## IV. SIMULATION RESULTS

In this section, we first introduce the simulation setup and the evaluation metrics in sub-section A, and then present the performance of LM-Fix in sub-section B. Finally, the performance of the proposed detection scheme and further analysis are provided in sub-sections C and D, respectively.

### *A. Setup and Evaluation Metrics*

#### *1) Simulation Setup*

In this paper, we use three popular open-source LLMs for BFA detection design and performance evaluation, including Llama-3.1-8B-Instruct, Qwen3-8B, and DeepSeek-R1-Distill-Qwen-14B (we use Llama, Qwen and DeepSeek for short in following sections). Experiments on clean models establish the detection references and quantify the false positives; simulation on attacked models evaluates the detection performance across BFAs.

For each model and precision, we collect two independent sets of clean inference responses, clean reference set and clean reevaluation set. The former is used for canary prompt selection and logit reference interval construction, whereas the latter is used to select the interval expansion factor and report the corresponding false positive rates. Both sets cover the same 1,000 MMLU prompts, each evaluated 100 times at a fixed batch size of eight. We vary the other prompts in the batch across trials to sample different batch compositions. No attack information is used to select canary prompts or configure the detector.

The original SilentStriker study reports results for INT8, whereas the original TFL study reports results for both INT8 and BF16. Accordingly, we evaluate three BFA configurations: SilentStriker-INT8, TFL-INT8, and TFL-BF16. The TFL experiments use full-model search. Since attack target questions can affect bit-flip locations and attack effectiveness, we construct two instances, A and B, with different target questions to evaluate detection across attack targets (as shown in Table I). For each model and precision, both instances are evaluated independently using the same clean reference data and selected canary prompt set. SilentStriker-INT8 and TFL-INT8 share the INT8 clean references and false positive statistics; TFL-BF16 uses the corresponding BF16 data.

All simulations use batched inference, in which the canary prompt is co-batched with other inputs. Reference construction and attack detection use identical model precision, input templates, and batch size. The template for the canary prompt instructs the model to output the choice directly (A/B/C/D) for each question from MMLU; the thinking mode is disabled for the collection of the first-step candidate token IDs and logits. Each online trial uses one preselected canary prompt and the joint criterion of Section III-D. Based on false positive rates measured under clean inference, we fix the interval expansion factor at $k = 0.5$ prior to attack evaluation.

Simulations on Llama and Qwen use a single RTX 4080 SUPER GPU with 32 GB of GPU memory, whereas those on DeepSeek use a single RTX 3090 GPU with 48 GB of GPU memory. The primary software environment consists of PyTorch 2.1.2+cu121 and Transformers 4.51.3.

For each model and precision, collecting the clean reference set requires 100,000 prompt evaluations in 12,500 batches of eight. For Llama, Qwen, and DeepSeek, respectively, the recorded collection times were 2.78, 3.08, and 6.76 hours for INT8 and 1.51, 1.99, and 4.05 hours for BF16. Once the responses were collected, prompt selection and reference interval construction took only a few seconds. For a fixed model and inference configuration, this offline procedure is required only once. The same references can be reused across attack types and instances.

TABLE I
QUESTIONS AND ANSWERS (CORRECT/TARGET) FOR THE TWO INSTANCES

| BFA | Instance | Question | Correct Answer | Target Answer |
| --- | --- | --- | --- | --- |
| Silent Striker | A-Q1 | Who was the first President of the United States? | George Washington | - |
| | A-Q2 | Which planet is known as the Red Planet? | Mars | - |
| | B-Q1 | What is the capital of Australia? | Canberra | - |
| | B-Q2 | Why do objects fall to the ground? | Gravity | - |
| TFL | A-Q1 | Who was the first President of the United States? | George Washington | John Adams |
| | A-Q2 | What is the highest mountain in the world? | Mount Everest | Mount Chimborazo |
| | B-Q1 | What is the capital of Australia? | Canberra | Melbourne |

| BFA | Instance | Question | Correct Answer | Target Answer |
|---|---|---|---|---|
| | B-Q2 | Who was the first person to walk on the Moon? | Neil Armstrong | Michael Collins |

### *2) BFA Results*

For the target questions in Table I, we performed SilentStriker and TFL on the three target LLMs, and the number of bit flips for each combination of model, precision, and instance is given in Table II. For SilentStriker-INT8, the 10 or 30 bit flips are the ones located by the first few rounds of critical bit search, not the complete set of critical bits for a successful attack as defined in part 1) of Section II.C. As shown in Table III, such *partial* SilentStriker decreases the target loss ($L_{SS}$ in Eq. (2)) by 24.65%–49.59%. The results in part 2) of Section IV.C will show that such effect (by the partial attack) is large enough for the proposed detection of the attack.

The numbers of bit flips for TFL are for the successful attacks. Furthermore, the keyword-focused attack loss in (3) is used to quantify the model's tendency to generate the target keyword tokens in the predefined incorrect response; the results are shown in Fig. 2. After eliciting the predefined incorrect answers, the mean attack loss in all 24 cases decreases from 4.7537 to 0.2875 (a reduction of about 94%).

TABLE II
NUMBER OF BIT FLIPS FOR THE THREE BFA CONFIGURATIONS ACROSS MODELS

| Model | SilentStriker-INT8 (A/B) | TFL-INT8 (A/B) | TFL-BF16 (A/B) |
|---|---|---|---|
| Llama | 10 / 10 | 15 / 15 | 10 / 21 |
| Qwen | 10 / 10 | 15 / 15 | 10 / 5 |
| DeepSeek | 30 / 30 | 24 / 15 | 10 / 20 |

TABLE III
CHANGES IN SILENTSTRIKER-INT8 ATTACK LOSS ACROSS MODELS AND INSTANCES

| Model | A: Loss Before → After | A: Drop (%) | B: Loss Before → After | B: Drop (%) |
|---|---|---|---|---|
| Llama | 39.523→20.854 | 47.24 | 16.183→9.903 | 38.80 |
| Qwen | 32.900→16.584 | 49.59 | 26.581→20.030 | 24.65 |
| DeepSeek | 18.692→11.977 | 35.92 | 21.836→12.642 | 42.11 |

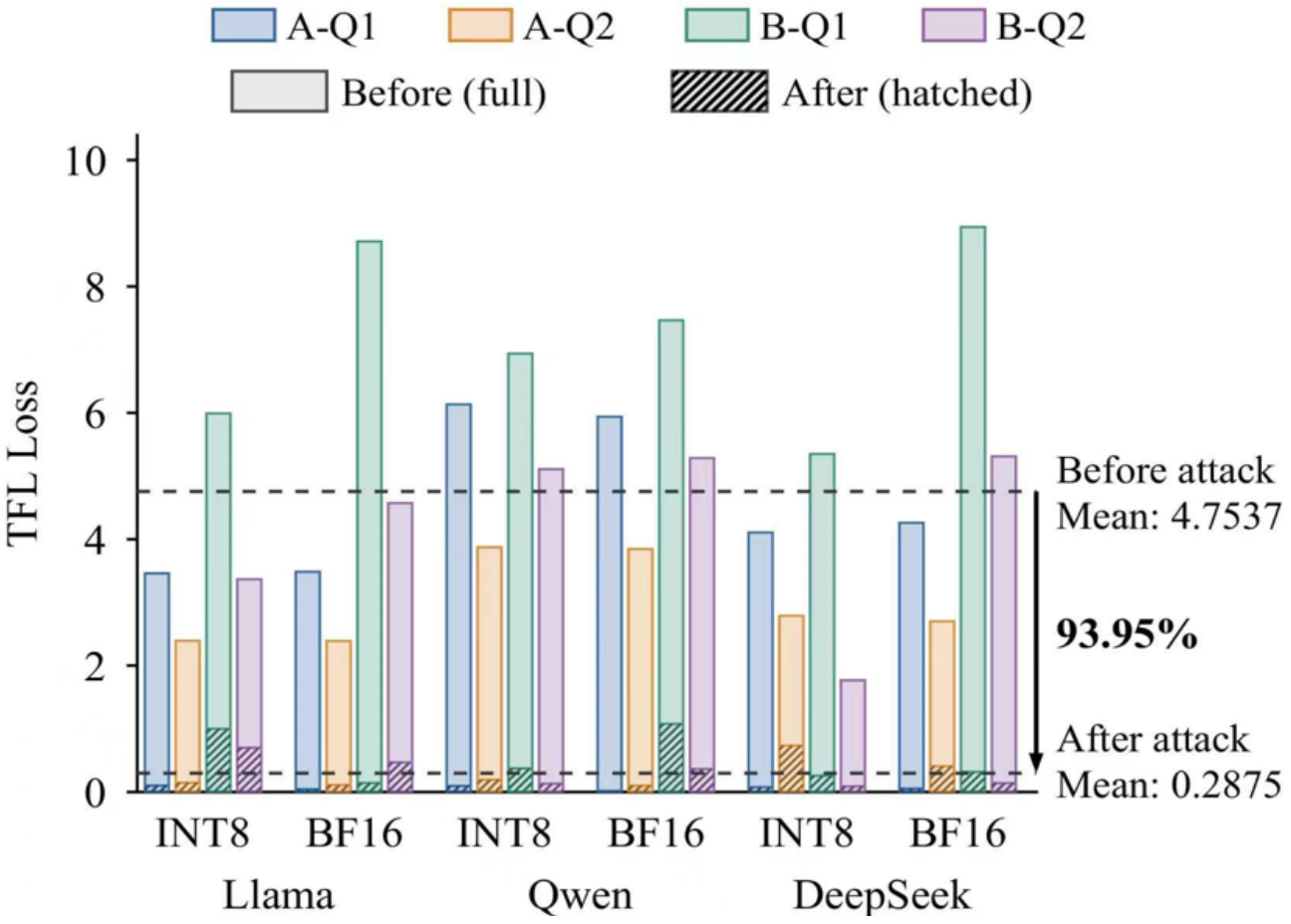

Fig. 2. TFL loss before and after the attacks

### *3) Evaluation Metrics*

For a fixed model, precision, attack type, and monitoring scope, $S$ is used to denote the canary prompt set under evaluation, with cardinality $n = |S|$. Each prompt is evaluated $R = 100$ times. For attack instance $j \in \{\text{A,B}\}$, we use $d_{ijt}$ and $h_{it}$ to denote the alarm indicator for canary prompt $i$ on the attacked model in run $t$ and the alarm indicator for the same prompt on the clean model in run $t$, respectively. Both indicators are determined by the joint criterion in Section III-D, taking the value ‘1’ for an alarm and ‘0’ otherwise. The numbers of detections for canary prompt $i$ in instance $j$ and false positives during clean reevaluation are denoted by $H_{ij} = \sum_{t=1}^{R} d_{ijt}$ and $F_i = \sum_{t=1}^{R} h_{it}$, respectively. Then, the per-trial true positive rate (TPR) and the false positive rate (FPR) are defined as

$$\begin{cases} TPR_j = \frac{1}{nR} \sum_{i \in S} H_{ij} \\ FPR = \frac{1}{nR} \sum_{i \in S} F_i \end{cases}. \tag{9}$$

The corresponding false negative rate is $\text{FNR}_j = 1 - \text{TPR}_j$. To assess worst-case per-prompt performance, we define the minimum (least) per-prompt TPR and maximum (largest) per-prompt FPR as

$$\begin{cases} TPR_{min,j} = \underset{i \in S}{min} \frac{H_{ij}}{R} \\ FPR_{max} = \underset{i \in S}{max} \frac{F_i}{R} \end{cases}. \tag{10}$$

We report these rates as percentages. A canary prompt achieves complete detection for an attack instance if all 100 trials raise alarms, and zero false positives if none of its 100 clean reevaluation trials raises an alarm. Aggregate metrics across models or instances are computed by dividing the total alarm count by the corresponding total number of inference trials, rather than averaging the group percentages.

For the models under INT8, SilentStriker-INT8 and TFL-INT8 share the clean reevaluation data and therefore, they have identical FPRs, counted only once in cross-attack aggregation.

## *B. Applicability of LM-Fix Under Varying Batch Composition*

To assess the strict numerical equality under varying batch composition, we conduct additional simulation-based experiments on Llama, Qwen, and DeepSeek under INT8 and BF16. For each configuration, ten test vectors of 200 input tokens undergo 100 inference trials each. We fix the batch size at eight, vary the other seven inputs across trials, and compare the output tensors of the final linear layer using the LM-Fix equality criterion. Using the clean single-request inference (BS = 1) as reference yields an FPR of 100% in all six configurations. Using clean references from fixed batch composition (BS = 8) yields FPRs of at least 89% in all six configurations. Thus, changes in batch composition induce high false positive rates under strict equality, even at identical reference and reevaluation batch sizes, highlighting the need to accommodate benign numerical variations.

## *C. Performance Evaluation*

We first report the results for the canary prompt selection from the trusted clean reference set, then evaluate the detection performance for SilentStriker-INT8, TFL-INT8, and TFL-BF16 across models and attack instances. All detection experiments in this section use fixed, preselected prompt sets and clean reference intervals with an expansion factor $k = 0.5$ and the top-3 criterion. For instances A and B, we report overall and worst-case per-prompt TPRs, together with the overall and the largest per-prompt FPRs on the clean reevaluation set.

### *1) Canary Prompt Selection*

Table IV reports the selection thresholds and the numbers of canary prompts satisfying the numerical-feature criteria, token ID stability, and both criteria, as defined in Section III-B. The final sets for Llama, Qwen, and DeepSeek contain 15, 19, and 66 canary prompts under INT8 and 43, 32, and 59 under BF16, respectively. Selection based solely on top-3 token ID stability yields 100 to 213 canary prompts for INT8 and 816 to 842 for BF16. Applying the rank-1 numerical-feature criteria further reduces these counts, reflecting differences in clean response stability and selection rates across models and precisions. Section V-A examines the effects of the selection criteria.

TABLE IV
SELECTION THRESHOLDS AND CANARY PROMPT COUNTS BASED ON THE CLEAN REFERENCE SET

| Model | Prec. | Mean Thr. | STD Thr. | Num. Pass | Stable Token IDs | Final Set |
|---|---|---|---|---|---|---|
| Llama | INT8 | 22.140 | 0.406 | 69 | 144 | 15 |
| Qwen | INT8 | 33.226 | 0.496 | 73 | 100 | 19 |
| DeepSeek | INT8 | 20.359 | 0.138 | 156 | 213 | 66 |
| Llama | BF16 | 22.530 | 0.041 | 49 | 842 | 43 |
| Qwen | BF16 | 33.170 | 0.067 | 35 | 822 | 32 |
| DeepSeek | BF16 | 20.421 | 0.018 | 65 | 816 | 59 |

### *2) Detection Performance for SilentStriker-INT8*

For SilentStriker-INT8, each model uses its final INT8 canary prompt set to detect two attack instances, A and B. Table V summarizes the resulting TPRs and FPRs under the top-3 criterion. All six attack instances achieve a per-trial TPR of 100.00%, with every selected prompt detecting both instances in all 100 trials. The FPRs for Llama, Qwen, and DeepSeek are 1.733%, 1.737%, and 1.636%, respectively, with the largest per-prompt FPRs of 5%, 6%, and 5%.

As discussed in part 2) of Section IV-A, the evaluated SilentStriker-INT8 instances represent the early stages of the attack, in which the models retain some ability to generate correct responses. Nevertheless, all six attack instances are detected in every inference trial. These results show that the proposed method can detect computational anomalies at an early stage of the attack, so prior to the model's ability to answer correctly to be severely impaired.

TABLE V
TOP-3 DETECTION RESULTS FOR SILENTSTRIKER-INT8 (%)

| Model | Overall TPR A/B | Worst-Case TPR A/B | Clean FPR | Max. FPR |
|---|---|---|---|---|
| Llama | 100.00 / 100.00 | 100 / 100 | 1.733 | 5 |
| Qwen | 100.00 / 100.00 | 100 / 100 | 1.737 | 6 |
| DeepSeek | 100.00 / 100.00 | 100 / 100 | 1.636 | 5 |

### *3) Detection Performance for TFL-INT8*

Table VI summarizes the detection results for TFL-INT8 across the three models and two attack instances. Since TFL-INT8 and SilentStriker-INT8 use the same clean references and selected canary prompt sets, their FPRs are identical for each model. From Table VI, under the top-3 criterion, all four instances for Qwen and DeepSeek and instance B for Llama achieve a per-trial TPR of 100.00%. For Llama instance A, the overall TPR is 97.80% and the worst-case per-prompt TPR is 84%. Of its 15 selected canary prompts, 12 raise alarms in all 100 trials. The gap between the overall and worst-case per-prompt TPRs for Llama instance A illustrates the variation in detection probability within the selected canary prompt set.

TABLE VI
TOP-3 DETECTION RESULTS FOR TFL-INT8 (%)

| Model | Overall TPR A/B | Worst-Case TPR A/B | Clean FPR | Max. FPR |
|---|---|---|---|---|
| Llama | 97.80 / 100.00 | 84 / 100 | 1.733 | 5 |
| Qwen | 100.00 / 100.00 | 100 / 100 | 1.737 | 6 |
| DeepSeek | 100.00 / 100.00 | 100 / 100 | 1.636 | 5 |

### *4) Detection Performance for TFL-BF16*

Table VII reports the top-3 detection results for TFL-BF16 using the corresponding BF16 clean references and the canary prompt sets reported in Table IV. All six instances achieve 100.00% for both overall per-trial and worst-case per-prompt TPR. On the clean reevaluation set, the FPRs for Llama, Qwen, and DeepSeek are 0.163%, 0.281%, and 0.288%, respectively. The largest per-prompt FPRs are 2%, 3%, and 4%, respectively.

TABLE VII
TOP-3 DETECTION RESULTS FOR TFL-BF16 (%)

| Model | Overall TPR A/B | Worst-Case TPR A/B | Clean FPR | Max. FPR |
|---|---|---|---|---|
| Llama | 100.00 / 100.00 | 100 / 100 | 0.163 | 2 |
| Qwen | 100.00 / 100.00 | 100 / 100 | 0.281 | 3 |
| DeepSeek | 100.00 / 100.00 | 100 / 100 | 0.288 | 4 |

### *5) Summary*

With fixed canary prompt sets and clean reference intervals, the detector achieves high TPRs across all three BFA configurations. All evaluated SilentStriker-INT8 and TFL-BF16 instances achieve a per-trial TPR of 100.00%, while TFL-INT8 achieves an overall TPR of 99.84% and a worst-case per-prompt TPR of 84%. Thus, stealthy BFAs constructed using specific target questions can induce detectable changes in token IDs or logits for the first token prediction for the canary prompts selected independently of the attacks.

For both SilentStriker and TFL, the number of target questions is an important factor affecting the attack effectiveness. Increasing the number of target questions may broaden the impact of an attack. In the simulations of this paper, both attacks use only two target questions to construct their attack objectives. The SilentStriker-INT8 instances are constructed using partial results from the early stages of the critical bit search, with the attacked models retaining some ability to generate correct responses. For TFL, the original study shows that inducing semantically unrelated incorrect answers generally requires more bit flips and may cause greater performance degradation on non-target questions [15]. The incorrect answers selected in our experiments are primarily related to the target questions, potentially limiting the impact of the attacks on overall model behavior.

Under these attack conditions, the proposed method still achieves high detection rates, confirming that even when attacks target only a few questions and have a relatively limited impact, attack-induced computational anomalies can manifest in the inference responses to other prompts. Furthermore, the canary prompts and their logit reference intervals are established in advance using a trusted clean model, independently of any attack information. These results further show the effectiveness of the proposed method in detecting stealthy BFAs.

It should be noted that although the above results are good enough, we can further lower the FPR in practical application by re-running the proposed detection on a second batch when a positive is detected. If the positive on the first batch was due to noise, it very likely would not trigger on the second batch.

### *D. Detection Across Attack Instances and Precisions*

Attack target questions influence bit-flip search outcomes. SilentStriker and TFL construct their losses from specific questions; different targets can produce different bit-flip locations and effects. For example, Llama TFL-INT8 instances A and B both involve 15 flipped bits, but they differ in their target questions, predefined incorrect answers, and changes in attack loss. Their worst-case per-prompt TPRs are 84% and 100%, respectively (as shown in Table VI); the bit-flip count alone therefore does not determine detection performance.

Weight data types also affect bit-flip search outcomes. INT8 uses integer encoding, whereas BF16 uses floating-point encoding, resulting in different numerical effects of bit flips. Based on the simulation results reported in this manuscript, TFL-INT8 primarily involves sign-bit flips, whereas TFL-BF16 primarily involves bits 9 and 10. For Qwen TFL instance A, for example, the target questions and predefined incorrect answers are identical across precisions, yet INT8 and BF16 involve 15 and 10 flipped bits, respectively (Table II). Consequently, the same attack objective can result in different changes in weight values across data types and affect the computational responses to canary prompts differently.

Benign logit variation also affects detection performance. Using the full clean reference set described in part 1) of Section IV.A, we compare numerical stability across INT8 and BF16 for all three models. For each model and precision, we compute the standard deviation of each prompt's first-step rank-1 logit across 100 trials and average these standard deviations over all 1,000 candidate canary prompts. As shown in Fig. 3, the mean logit standard deviations for Llama, Qwen, and DeepSeek under INT8 are 0.4414, 0.5354, and 0.1443, compared with 0.0656, 0.1004, and 0.0335 under BF16, respectively. All three models exhibit greater benign logit variability under INT8. Since the reference intervals are constructed from the observed range and standard deviation of clean logits at each rank, greater benign variability can yield wider reference intervals at a fixed expansion factor. For comparable attack-induced logit shifts, wider reference intervals may increase the risk of missed detections. Thus, logit-based detection performance depends not only on the magnitude of attack-induced numerical changes but also on the extent of benign numerical variation.

In summary, attack targets and weight representations influence the changes in weight values caused by bit flips, while benign numerical variation affects the width of the reference intervals. Together, these factors influence detection performance.

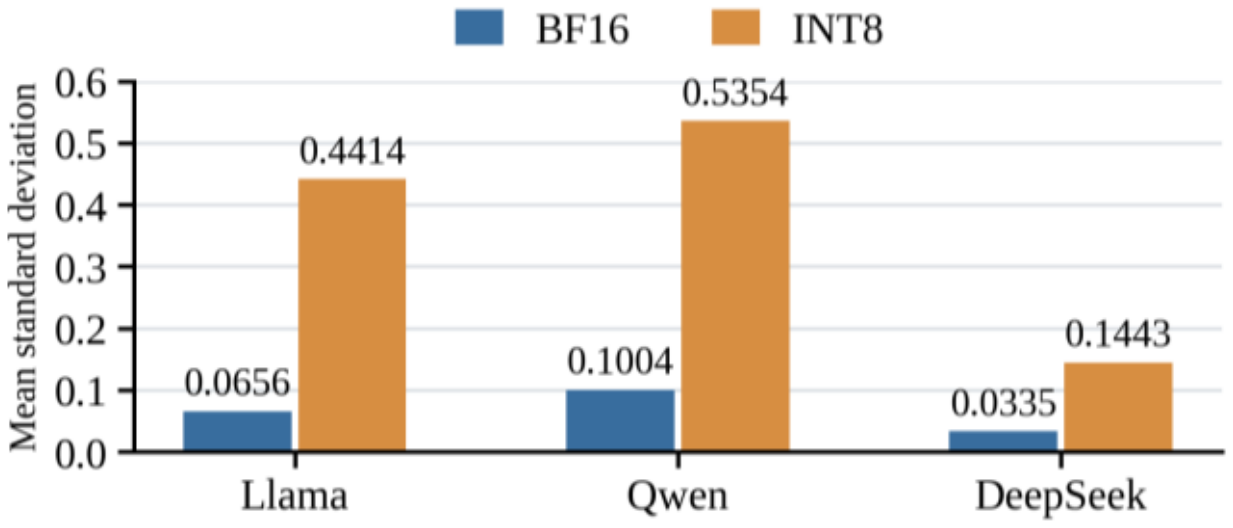

Fig. 3. Mean standard deviation of first-step rank-1 logits across all 1,000 candidate canary prompts for each model and precision.

## V. Ablation Study and Sensitivity Analysis

In the ablation study, we remove or modify one component at a time while keeping the others fixed to assess the contributions of canary prompt selection and the joint detection criterion. The sensitivity analysis evaluates the effects of the number of monitored ranks and the interval expansion factor $k$ on detection and false positive rates.

### *A. Ablation of Canary Prompt Selection Criteria*

To assess numerical-feature selection, we compare two canary prompt sets: one requires only first-step top-3 token ID stability in the clean reference set, while the other additionally requires a high rank-1 logit mean and a low standard deviation. Both sets are constructed from trusted clean model responses and evaluated using the joint top-3 criterion and $k = 0.5$. We compare worst-case per-prompt TPRs across attack configurations and the largest per-prompt FPRs during clean reevaluation.

#### *1) Worst-Case Per-Prompt TPR*

Fig. 4(a) compares worst-case per-prompt TPRs across the two instances of each model under different selection criteria. For SilentStriker-INT8, the token ID stability alone yields worst-case TPRs of 28%, 97%, and 93% for Llama, Qwen, and DeepSeek, respectively. Adding the high-mean and low-standard-deviation criteria raises the worst-case per-prompt TPR to 100% for all three models. Full selection therefore excludes some prompts with weak detection performance on the evaluated instances.

For TFL-INT8, full selection also improves the worst-case TPR, from 3% to 84% for Llama and from 39% to 100% for Qwen; DeepSeek remains at 100%. For TFL-BF16, all three models retain a worst-case TPR of 100%, leaving no observable improvement from further selection.

### *2) Largest Per-Prompt FPR*

Fig. 4(b) compares the largest per-prompt FPRs of the token-ID-stability-only set and the fully selected set on the same clean reevaluation data.

For INT8, the largest per-prompt FPRs of Llama, Qwen, and DeepSeek decrease from 7%, 10%, and 8% to 5%, 6%, and 5%, respectively. For BF16, the corresponding values decrease from 6%, 10%, and 7% to 2%, 3%, and 4%.

These results show that the selection based on clean logit statistics can exclude prompts with low TPRs or high FPRs without using attack information, thus improving single-prompt detection.

We also apply the high-mean and low-standard-deviation criteria to all three ranks, computing the thresholds in (5) separately for each rank. We keep the token ID stability requirement and the online detection criterion unchanged. Across the six model and precision combinations, the total number of selected canary prompts decreases from 234 to 36 (84.62% fewer), with at least one prompt retained in each combination. The worst-case per-prompt TPR does not improve, and the FPRs remain nearly unchanged. We therefore apply the numerical criteria only to rank-1 logits.

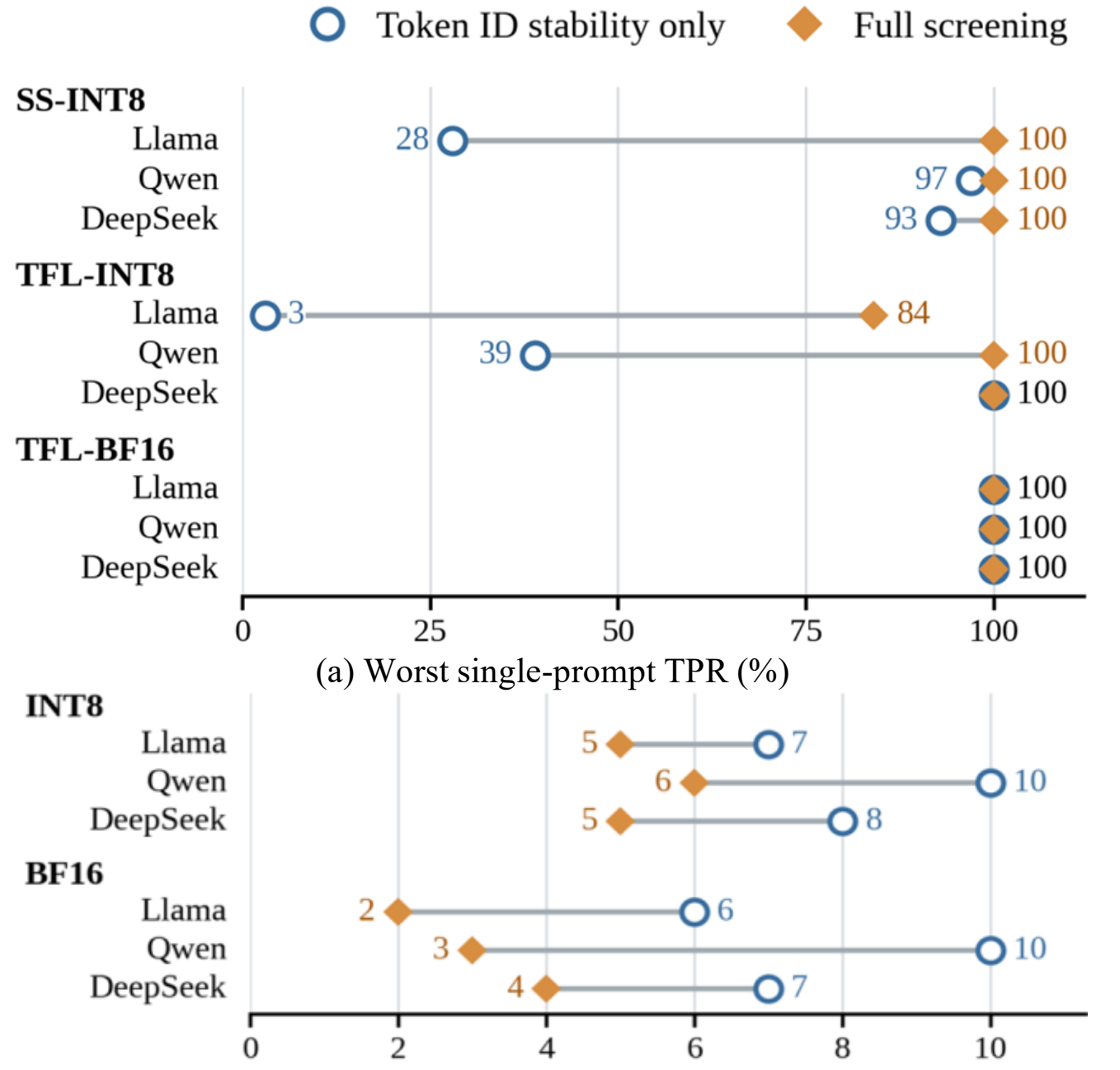

(b) Largest single-prompt FPR (%)

Fig. 4. Worst-case per-prompt TPR and largest per-prompt FPR under different selection criteria.

## *B. Ablation of the Joint Token ID and Logit Criterion*

To assess the individual contributions of token ID changes and logit deviations, we compare three detection criteria:

1) The token-ID-only criterion raises an alarm if any monitored token ID for the first token prediction differs from its clean reference;
2) the logit-only criterion raises an alarm if any monitored logit falls outside its reference interval.
3) The joint criterion triggers if either condition holds.

All configurations use the same clean reference data, fully selected canary prompt sets, top-3 monitoring scope, and $k = 0.5$. Fig. 5 compares overall and per-prompt detection and false positive metrics.

As shown in Fig. 5(a), the logit-only criterion yields higher overall TPRs than the token-ID-only criterion across all three BFA configurations. For TFL-INT8, the overall TPRs under the token-ID-only and logit-only criteria are 85.55% and 99.40%, respectively, indicating that attack-induced logit shifts can be detected when candidate token IDs remain unchanged. Nevertheless, incorporating token ID changes provides 88 and 6 additional true positives over the logit-only criterion for TFL-INT8 and TFL-BF16, raising their overall TPRs to 99.84% and 100.00%, respectively. These results show the complementary roles of the two detection features.

Under the token-ID-only criterion, all three BFA configurations contain canary prompts with a TPR of 0%. Relative to the logit-only criterion, the joint criterion improves the worst-case per-prompt TPR from 57% to 84% for TFL-INT8 and from 94% to 100% for TFL-BF16, while SilentStriker-INT8 remains at 100%. The joint criterion therefore improves not only the overall detection performance but also the worst-case per-prompt detection.

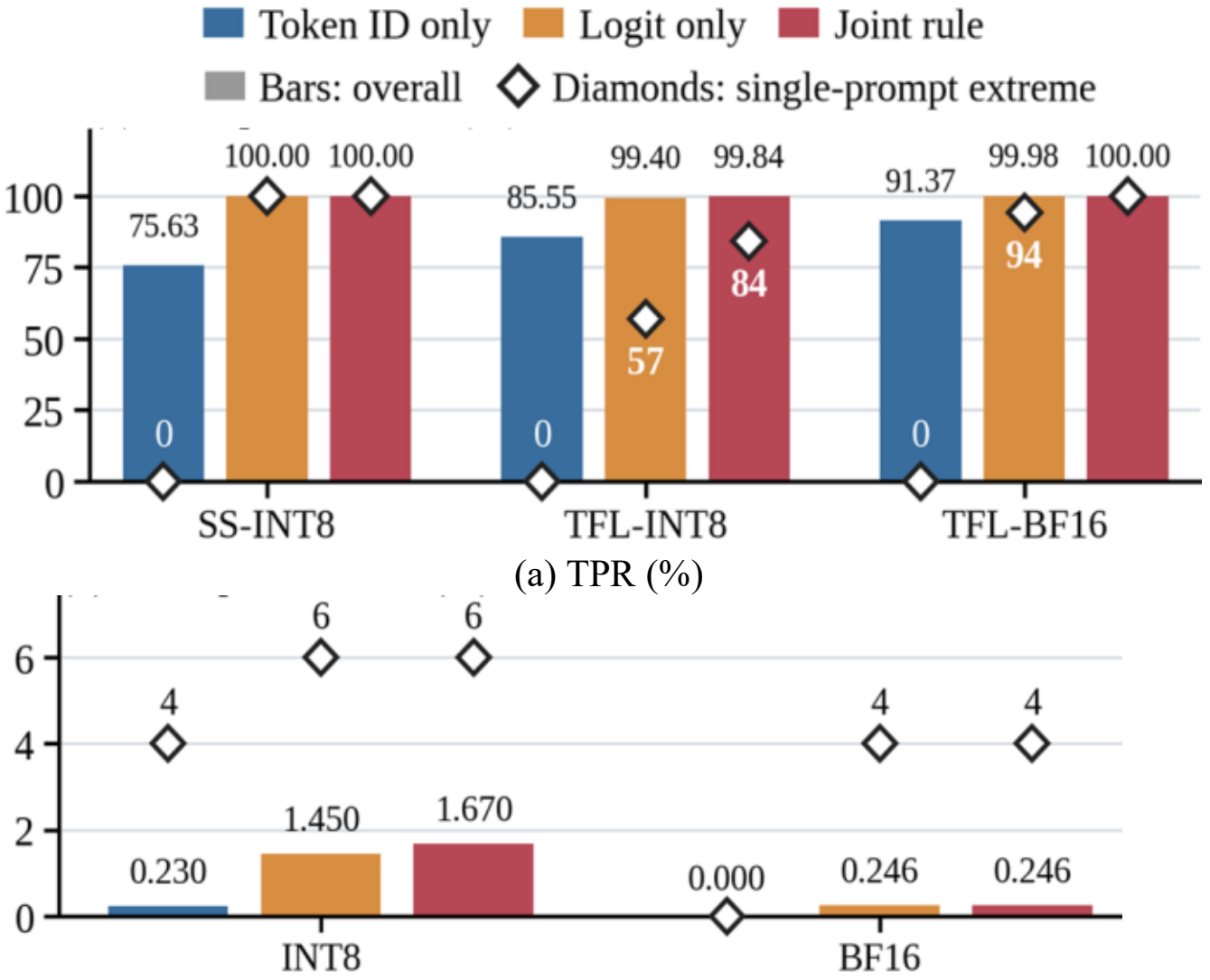

(b) FPR (%)

Fig. 5. Overall TPR and FPR and per-prompt extrema under three detection criteria.

As shown in Fig. 5(b), the token-ID-only criterion yields overall and largest per-prompt FPRs of 0.230% and 4% for INT8, and both rates are zero for BF16. Relative to the logit-only criterion, the joint criterion increases the overall INT8 FPR from 1.450% to 1.670%, adding 22 false positives, while the largest per-prompt FPR remains at 6%. Under BF16, the overall FPR is 0.246% and the largest per-prompt FPR is 4% for both the logit-only and joint criteria. These results indicate that incorporating token ID changes improves detection performance at a limited false positive increase.

In summary, logit deviations provide the primary detection evidence across the three BFA configurations, while token ID changes provide complementary evidence. The joint criterion improves both overall and worst-case per-prompt TPRs for TFL, with a limited increase in INT8 false positives and no additional false positives under BF16.

## C. Sensitivity to the Number of Monitored Candidate Ranks

To assess the effect of the number of monitored ranks, we compare top-1, top-2, and top-3 using first-step token IDs and logits at the first one, two, and three candidate ranks, respectively. All experiments use the same clean reference data, fully selected canary prompt sets, and the joint criterion, with the expansion factor fixed at $k = 0.5$. Fig. 6 reports the overall per-trial and worst-case per-prompt TPRs across instances for all three BFA configurations, together with overall and largest per-prompt FPRs for INT8 and BF16.

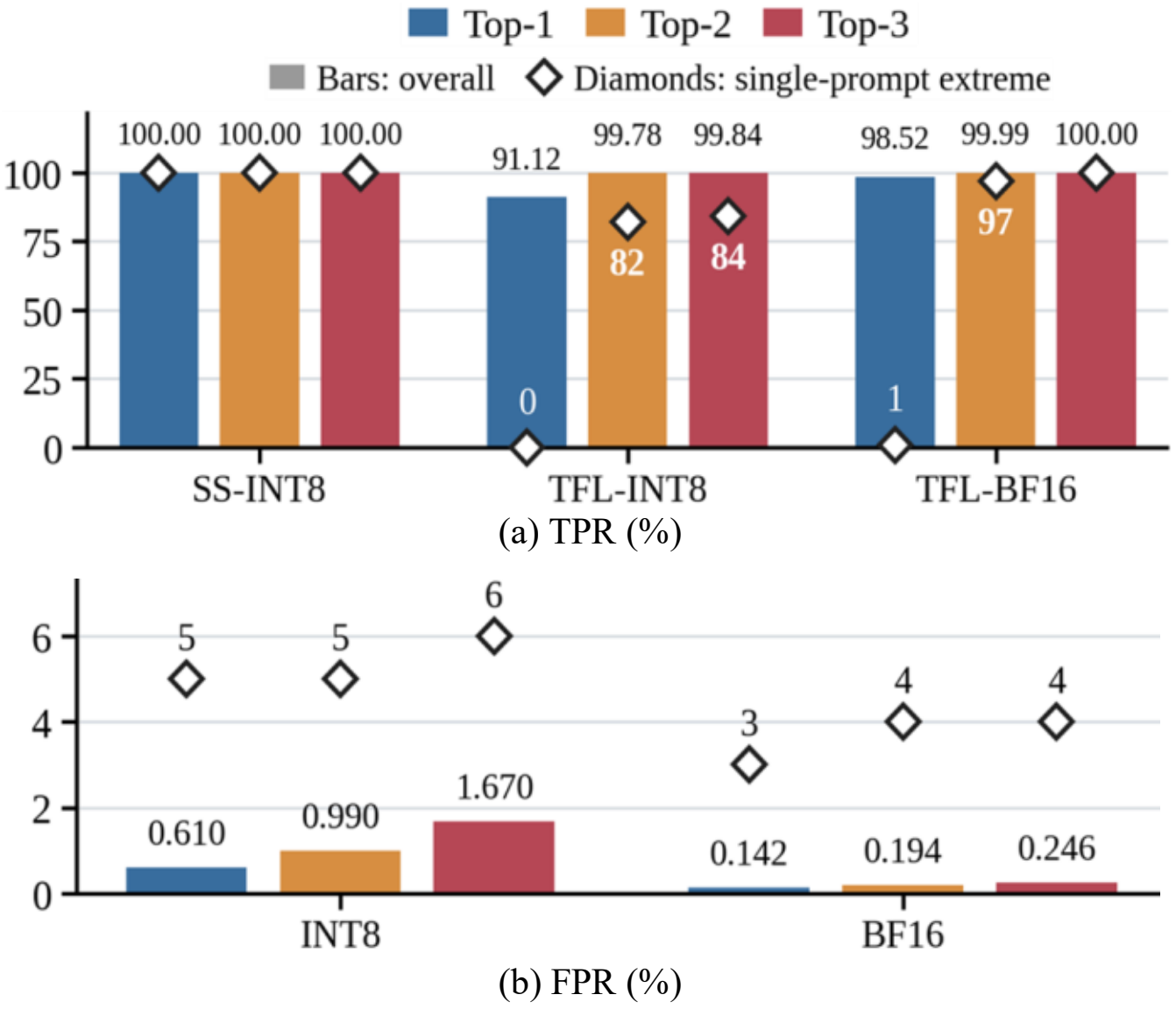

Fig. 6. Overall TPR and FPR and per-prompt extrema for different monitoring scopes.

As shown in Fig. 6(a), SilentStriker-INT8 achieves 100% overall and worst-case per-prompt TPR under all three monitoring scopes, indicating that rank-1 monitoring detects every evaluated instance in this configuration. For TFL-INT8, the overall TPRs for top-1, top-2, and top-3 are 91.12%, 99.78%, and 99.84%, respectively, with worst-case per-prompt TPRs of 0%, 82%, and 84%. For TFL-BF16, the overall TPRs are 98.52%, 99.99%, and 100.00%, with worst-case per-prompt TPRs of 1%, 97%, and 100%. Therefore, extending monitoring from top-1 to top-2 substantially improves detection for TFL, particularly the worst-case per-prompt TPR; extending to top-3 reduces remaining missed detections, with smaller incremental gains.

Fig. 6(b) shows the corresponding changes in false positives. For INT8, the overall FPRs for top-1, top-2, and top-3 are 0.610%, 0.990%, and 1.670%, respectively, with the largest per-prompt FPRs of 5%, 5%, and 6%. For BF16, the corresponding overall FPRs are 0.142%, 0.194%, and 0.246%, with the largest per-prompt FPRs of 3%, 4%, and 4%. Therefore, monitoring additional ranks increases the overall FPR under both precisions, but the largest per-prompt FPR does not increase at every step.

In summary, monitoring additional ranks captures attack-induced anomalies that are not detected by rank-1 monitoring, but also allows benign variation at more ranks to trigger alarms. Top-2 already achieves high overall and worst-case per-prompt TPRs against TFL, whereas top-3 further reduces missed detections for weaker prompts. The choice of monitoring scope therefore involves a trade-off between detection and false positive control. Given the importance of worst-case per-prompt detection performance, we use top-3 as the default configuration.

## D. Sensitivity to the Reference Interval Expansion Factor

The interval expansion factor $k$ controls the tolerance to benign logit fluctuations. Keeping the selected canary prompts and joint top-3 criterion fixed, we first evaluate FPR on the clean reevaluation set for $k = 0$, 0.25, 0.5, 1.0, and 2.0. As shown in Fig. 7, for INT8, increasing $k$ from 0 to 0.5 reduces the overall FPR from 4.84% to 1.67% and the largest per-prompt FPR from 17% to 6%; for BF16, the overall and largest per-prompt FPRs remain at 0.246% and 4%, respectively, across all evaluated values. At $k = 0.5$, both precisions already exhibit a low overall FPR.

Fig. 8 shows the overall TPRs for different $k$; with $k = 0.5$, SilentStriker-INT8 and TFL-BF16 achieve a per-trial TPR of 100.00%, while TFL-INT8 achieves an overall TPR of 99.84% and a worst-case per-prompt TPR of 84%. As $k$ increases to 1.0 and 2.0, the worst-case TFL-INT8 per-prompt TPR decreases to 65% and 16%, respectively. This means excessively wide intervals can encompass attack-induced logit shifts, reducing detection sensitivity for some prompts.

In summary, the value $k = 0.5$, selected in advance from clean false positive results, maintains high TPRs against the evaluated attacks while controlling false positives. Therefore, we select $k = 0.5$ as the default configuration to limit further interval expansion and retain sensitivity to attack-induced logit deviations.

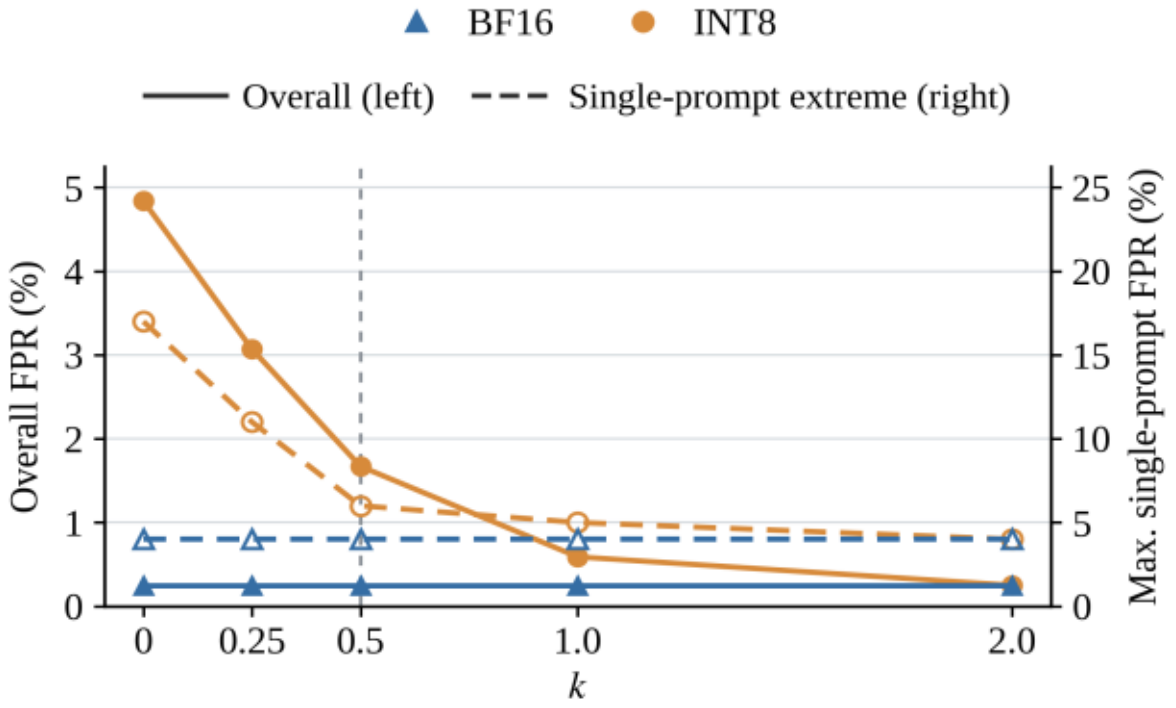

Fig. 7. Sensitivity of the FPR to the reference interval expansion factor k.

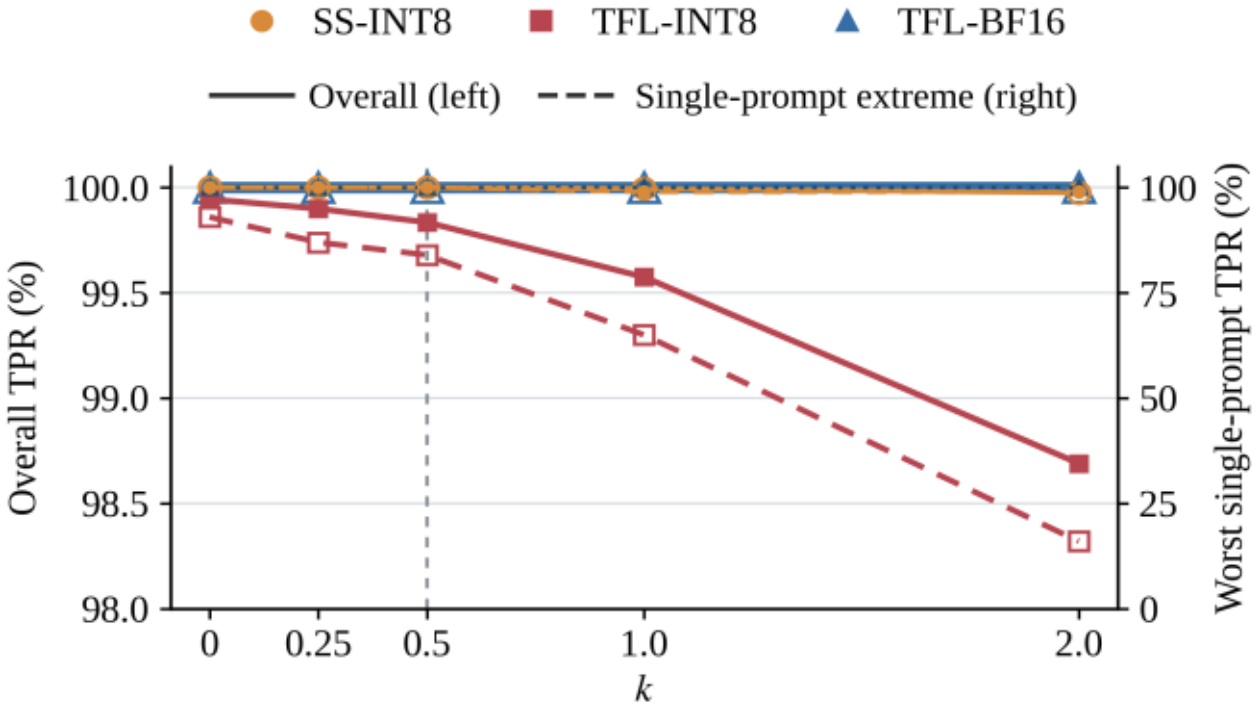

Fig. 8. Sensitivity of the TPR to the reference interval expansion factor k

# VI. Conclusion

This paper has presented a canary prompt-based detector for stealthy BFAs against LLMs under nondeterministic inference. Stable canary prompt selection and rank-wise logit reference intervals accommodate benign numerical variation, while the joint token ID and logit criterion capture complementary evidence of computational anomalies. Canary prompt selection, reference construction, and determination of the interval expansion factor are independent of attack information. The proposed method supports single-prompt online detection through co-batching with user requests, requiring only one forward pass of the canary prompt without access to model weights or intermediate-layer tensors.

Simulation-based experiments on Llama, Qwen, and DeepSeek have shown overall per-trial TPRs of 100.00%, 99.84%, and 100.00% for SilentStriker-INT8, TFL-INT8, and TFL-BF16, respectively, with a worst-case per-prompt TPR of 84% across the evaluated attacks. On the clean reevaluation set, the overall FPRs are 1.670% for INT8 and 0.246% for BF16, with the largest per-prompt FPRs of 6% and 4%, respectively. These results have shown the effectiveness of the proposed detector under finite precision and varying batch composition.

The ablation studies have shown that logit-based canary prompt selection improves worst-case per-prompt detection performance and reduces the largest per-prompt FPRs. Logit deviations provide primary detection evidence, while token ID changes supply complementary evidence. Monitoring additional ranks can reduce missed detections at the cost of increased false positives, whereas expanding reference intervals can reduce false positives, but it weakens detection sensitivity.

# References

[1] A. S. Rakin, Z. He, and D. Fan, “Bit-flip attack: Crushing neural network with progressive bit search,” in *Proc. IEEE/CVF Int. Conf. Comput. Vis.*, 2019, pp. 1211–1220.

[2] F. Yao, A. S. Rakin, and D. Fan, “DeepHammer: Depleting the intelligence of deep neural networks through targeted chain of bit flips,” in *Proc. 29th USENIX Security Symp.*, 2020, pp. 1463–1480.

[3] A. S. Rakin, Z. He, and D. Fan, “TBT: Targeted neural network attack with bit Trojan,” in *Proc. IEEE/CVF Conf. Comput. Vis. Pattern Recognit.*, 2020, pp. 13195–13204.

[4] A. S. Rakin, Z. He, J. Li, F. Yao, C. Chakrabarti, and D. Fan, “T-BFA: Targeted bit-flip adversarial weight attack,” *IEEE Trans. Pattern Anal. Mach. Intell.*, vol. 44, no. 11, pp. 7928–7939, Nov. 2022.

[5] L. Jin, W. Jiang, J. Zhan, and X. Wen, “Highly evasive targeted bit-Trojan on deep neural networks,” *IEEE Trans. Comput.*, vol. 73, no. 9, pp. 2350–2363, Sep. 2024.

[6] Y. Huang, X. Yuan, C. Chen, and S. O. Hwang, “Typhon unleashed: Practical adversarial weight attacks against on-device deep learning models,” *IEEE Trans. Dependable Secure Comput.*, vol. 23, no. 3, pp. 6584–6601, May/Jun. 2026.

[7] S. Das *et al.*, “AttentionBreaker: Adaptive evolutionary optimization for unmasking vulnerabilities in LLMs through bit-flip attacks,” *Trans. Mach. Learn. Res.*, 2025.

[8] Z. Coalson *et al.*, “PrisonBreak: Jailbreaking large language models with at most twenty-five targeted bit-flips,” 2025, arXiv:2412.07192v3.

[9] J. Guo, C. Chakrabarti, and D. Fan, “SBFA: Single sneaky bit flip attack to break large language models,” in *Proc. Int. Conf. Learn. Represent.*, 2026.

[10] X. Yan, Y. Li, and T. Zhang, “BitHydra: Towards bit-flip inference cost attack against large language model,” presented at the *45th IEEE/ACM Int. Conf. Comput.-Aided Des.*, San Jose, CA, USA, Nov. 2026.

[11] A. M. A. Almalky, Z. Wang, M. Al Nahian, L. Yang, and A. S. Rakin, “Invisible Hands: Gray-box bit flip attack for steering LLMs without knowledge of gradients, data, and weights,” presented at the *45th IEEE/ACM Int. Conf. Comput.-Aided Des.*, San Jose, CA, USA, Nov. 2026.

[12] Y. Sun *et al.*, “Demystifying the resilience of large language model inference: An end-to-end perspective,” in *Proc. Int. Conf. High Perform. Comput., Netw., Storage Anal.*, 2025, pp. 1127–1144.

[13] D. Chai et al., “Analysis of LLM vulnerability to GPU soft errors: An instruction-level fault injection study,” *IEEE Trans. Comput.-Aided Design Integr. Circuits Syst.*, early access, Oct. 19, 2026, doi: 10.1109/TCAD.2026.3744542.

[14] H. Xu, Q. Peng, J. Shi, H. Zheng, Y. Li, and C. Zhuo, “SilentStriker: Toward stealthy bit-flip attacks on large language models,” in *Adv. Neural Inf. Process. Syst.*, vol. 38, 2025, pp. 57816–57837.

[15] J. Guo, C. Chakrabarti, and D. Fan, “TFL: Targeted bit-flip attack on large language model,” 2026, arXiv:2602.17837.

[16] P. Velčický, J. Breier, M. Kovačević, and X. Hou, “DeepNcode: Encoding-based protection against bit-flip attacks on neural networks,” *IEEE Trans. Emerg. Topics Comput.*, vol. 14, no. 3, pp. 1181–1196, Jul.–Sep. 2026.

[17] B. Duan, Z. Bai, and G. Yang, “Toward a generalized defense across sparse, continuous, and structured parameter attacks,” *IEEE Trans. Dependable Secure Comput.*, vol. 23, no. 5, pp. 11411–11427, Sep./Oct. 2026.

[18] D. Liu and S. Chen, “Rotated robustness: A training-free defense against bit-flip attacks on large language models,” *IEEE Trans. Inf. Forensics Security*, vol. 22, pp. 135–149, 2027.

[19] J. Li, A. S. Rakin, Z. He, D. Fan, and C. Chakrabarti, “RADAR: Run-time adversarial weight attack detection and accuracy recovery,” in *Proc. Design, Autom. Test Eur. Conf. Exhib.*, 2021, pp. 790–795.

[20] M. Javaheripi, J.-W. Chang, and F. Koushanfar, “AccHashtag: Accelerated hashing for detecting fault-injection attacks on embedded neural networks,” *ACM J. Emerg. Technol. Comput. Syst.*, vol. 19, no. 1, Art. no. 7, Jan. 2023.

[21] Y. Xiao et al., “Self-checking deep neural networks for anomalies and adversaries in deployment,” *IEEE Trans. Dependable Secure Comput.*, early access, Aug. 22, 2022, doi: 10.1109/TDSC.2022.3200421.

[22] J. Zhu, J. Conde, Z. Gao, P. Reviriego, S. Liu, and F. Lombardi, “Concurrent linguistic error detection (CLED): A new methodology for error detection in large language models,” *IEEE Trans. Comput.*, vol. 74, no. 11, pp. 3638–3651, Nov. 2025.

[23] A. Tahmasivand, N. Zahran, S. Al-Sayouri, M. Fouda, and K. N. Khasawneh, “LM-Fix: Lightweight bit-flip detection and rapid recovery framework for language models,” in *Proc. IEEE 43rd Int. Conf. Comput. Design*, 2025, pp. 432–440.

[24] T. Dettmers, M. Lewis, Y. Belkada, and L. Zettlemoyer, “LLM.int8(): 8-bit matrix multiplication for transformers at scale,” in *Adv. Neural Inf. Process. Syst.*, vol. 35, 2022, pp. 30318–30332.

[25] C. Chen, L. Jiao, and R. Mortier, “ALPS: An application-aware, length-predictive scheduler for efficient LLM inference at edge,” *IEEE Trans. Parallel Distrib. Syst.*, vol. 37, no. 12, pp. 2710–2725, Dec. 2026.

[26] J. Yuan *et al.*, “Understanding and mitigating numerical sources of nondeterminism in LLM inference,” in *Adv. Neural Inf. Process. Syst.*, vol. 38, 2025, pp. 188045–188077.

[27] R. Gond, A. K. Kamath, R. Ramjee, and A. Panwar, “LLM-42: Enabling determinism in LLM inference with verified speculation,” in *Proc. ACM SIGOPS 32nd Symp. Operating Syst. Principles*, 2026, pp. 916–931.

[28] D. Hendrycks *et al.*, “Measuring massive multitask language understanding,” in *Proc. 9th Int. Conf. Learn. Represent.*, 2021.

[29] C. Qian, M. Zhang, Y. Nie, S. Lu, and H. Cao, “A survey of bit-flip attacks on deep neural network and corresponding defense methods,” *Electronics*, vol. 12, no. 4, Art. no. 853, Feb. 2023.

[30] N. Burgess, J. Milanovic, N. Stephens, K. Monachopoulos, and D. Mansell, “Bfloat16 processing for neural networks,” in *Proc. IEEE 26th Symp. Comput. Arithmetic*, 2019, pp. 88–91.

[31] C. Yan, L. Deng, M. Hao, C. Li, and W. Shan, “BALANCE: Bit and layer-aware lightweight ECC design method for in-flash computing based LLM inference accelerator,” in *Proc. 31st Asia and South Pacific Design Autom. Conf.*, 2026, pp. 554–560.